\documentclass[pdflatex,sn-mathphys-num]{sn-jnl}

\usepackage{graphicx}%
\usepackage{amsmath,amssymb,amsfonts}%
\usepackage{amsthm}%
\usepackage{booktabs}%
\usepackage{xcolor}%

\theoremstyle{thmstyleone}%
\newtheorem{proposition}{Proposition}%
\newtheorem{lemma}{Lemma}%
\newtheorem{corollary}{Corollary}%
\theoremstyle{thmstyletwo}%
\newtheorem{remark}{Remark}%

\newcommand{\Dmin}{\Delta_{\min}}
\newcommand{\bx}{\mathbf{x}}
\newcommand{\psucc}{p_{\mathrm{succ}}}

\begin{document}

\title[Gap cost of one-hot penalties under hardware rescaling]{Hardware Rescaling Sets the Gap Cost of One-Hot Penalties in Quantum Annealing}

\author*[1]{\fnm{Zeyu} \sur{Yang}}\email{zeyu.yang@aalto.fi}

\affil*[1]{\orgname{Aalto University}, \orgaddress{\city{Espoo}, \country{Finland}}}

\abstract{Constrained problems are usually sent to quantum annealers as quadratic unconstrained binary optimization (QUBO) problems, with the constraints added as a penalty.
A driver that commutes with the constraint, such as an XY driver for one-hot groups, removes the penalty and has often been found to give a larger minimum gap.
We ask where this difference comes from.
For transverse-field annealing with a one-hot penalty of weight $A$, we prove that after rescaling to a fixed hardware range the minimum gap is at most $4\delta_C/(2A-w)$, where $\delta_C$ is the cost gap between the two best feasible solutions and $w$ the largest within-group cost coupling. Without rescaling the bound does not depend on $A$.
Exact diagonalization of random one-hot assignment problems, with the penalty weight tuned per instance, agrees.
Under D-Wave-style rescaling the XY gap is a median $2.28$ times larger, against $1.25$ without rescaling, and the XY driver reaches $90\%$ success $2.9$ times sooner, against $1.3$.
Most of the gap lost to the penalty is thus lost to the dynamic range it occupies.}

\keywords{quantum annealing, constrained optimization, penalty methods, XY driver, spectral gap, hardware rescaling}

\maketitle

\section{Introduction}

Many combinatorial optimization problems carry hard constraints.
In assignment, scheduling and graph colouring, for example, every variable must take exactly one of several values.
Quantum annealing~\cite{kadowaki1998qa,albash2018aqc} handles such problems by encoding each variable in a group of qubits under a one-hot constraint and adding the constraint to the cost as a quadratic penalty, which turns the task into a quadratic unconstrained binary optimization (QUBO) problem~\cite{lucas2014ising}.
The QUBO can then be run on a transverse-field (TF) annealer built from superconducting flux qubits~\cite{johnson2011manufactured}.

The penalty is convenient, but it has a price.
It needs dense couplings inside each group, and its weight $A$ must exceed a threshold so that the optimum stays feasible, a threshold that is rarely known in advance.
A well-chosen $A$ can enlarge the minimum gap~\cite{roch2023penalty}.
Recent work also shows that the value of $A$ changes which ground states the annealer samples and how often it succeeds~\cite{ide2026unfair,ide2026sampling}.

A different route avoids the penalty altogether.
If the driver Hamiltonian commutes with the constraint, the constraint becomes a conserved quantity and the dynamics never leave the feasible subspace~\cite{hen2016cqa,hen2016driver,leipold2022linear}.
For one-hot groups the natural choice is an XY driver, built from the exchange terms $\tfrac12(X_iX_j+Y_iY_j)$ of the Pauli operators on qubits $i$ and $j$, which moves a single excitation between the qubits of a group. The same operator is used as a constraint-preserving mixer in the quantum alternating operator ansatz~\cite{hadfield2019qaoa,wang2020xy}.
Hen and Spedalieri introduced this construction, including ring drivers for the one-hot groups of graph coloring, and on graph partitioning found that the constraint-preserving driver gave a minimum gap about three times larger than a penalty~\cite{hen2016cqa}.
Since the anneal time needed to stay in the ground state grows as the minimum gap shrinks~\cite{jansen2007bounds,albash2018aqc}, such a difference matters for run time.

Later studies looked at this comparison from several sides.
Gupta and Hassan studied how the choice of exchange edges in a fixed-cardinality XY driver changes the minimum gap~\cite{gupta2026gap}.
They noted that the gap at the end of the anneal does not depend on the driver and caps the minimum gap.
Igata et al.\ compared constrained and penalty annealing on graph partitioning without rescaling the Hamiltonian~\cite{igata2024cqa}.
They found that the constraint-preserving driver did not always give the larger gap, and that the penalty model often reached a higher success probability.
Doucet et al.\ argued from D-Wave data that large penalties force a stronger global rescaling and shrink the physical energy scale of the problem~\cite{doucet2026thermo}.
Ohno and Togawa showed that this rescaling leaves small coefficients exposed to control errors, and they reduced the dynamic range of embedded Hamiltonians to limit the damage~\cite{ohno2026precision}.
These results leave open how much of the gap difference comes from the rescaling and how much from the spectra of the two models.

This paper addresses this question.
On real hardware every coefficient must fit a fixed range, so the problem Hamiltonian is divided by its largest coefficient before it is programmed~\cite{ohno2026precision}.
With a penalty, that largest coefficient is the penalty coupling itself, and the cost terms that actually select the answer are scaled down together with it.
We show that this rescaling accounts for most of the gap loss and that it caps the gap by a quantity that falls as $1/A$.

The question also has a hardware side.
Flux-qubit annealers produce only longitudinal couplings of the form $Z_iZ_j$ (ZZ couplings), and an XY term requires coupling through both charge and flux, which has so far been shown for two qubits~\cite{ozfidan2020nonstoquastic}.
In transmon circuits~\cite{koch2007transmon} the situation is reversed: capacitive coupling produces excitation exchange directly, and tunable couplers can switch it on and off~\cite{krantz2019guide,yan2018tunable}.
If most of the cost of the penalty is a dynamic-range cost, platforms with native XY coupling could avoid it.
We do not model any specific device in this work. Hardware enters only through the rescaling of the coefficients.

Our contributions are the following.
\begin{itemize}
\item \emph{A bound that isolates the rescaling effect} (Proposition~\ref{prop:main}). Under hardware rescaling the TF minimum gap is bounded by a quantity that falls as $1/A$, whereas without rescaling the bound does not depend on $A$.
\item \emph{An exact-diagonalization comparison against a tuned penalty.} With the penalty weight optimized per instance, the XY gap is a median $2.28$ times larger under rescaling but only $1.25$ times larger without it, and the bound holds on every instance and is consistent with how the advantage grows with $A$. The slow growth of the advantage with problem size follows the ratio of the rescaling factors of the two models.
\item \emph{Finite-time anneals.} Under rescaling the XY driver reaches a success probability of $0.9$ a median $2.9$ times sooner than the best-tuned penalty, against $1.3$ times without rescaling, and the speed-up correlates strongly with the gap ratio.
\end{itemize}
We comment on possible hardware implications in Section~\ref{sec:discussion}.

\section{Background}

\subsection{Annealing and the minimum gap}
We write $X_i$, $Y_i$ and $Z_i$ for the Pauli operators on qubit $i$.
An annealer interpolates $H(s)=(1-s)H_D+sH_P$ from a driver $H_D$ to a problem Hamiltonian $H_P$, with $s\in[0,1]$.
At $s=0$ the system starts in the ground state of the driver, which is easy to prepare.
At $s=1$ the ground state of $H_P$ encodes the answer.
If $s$ changes slowly enough, the state follows the instantaneous ground state from one end to the other.
Let $E_0(s)\le E_1(s)$ be the two lowest eigenvalues of $H(s)$, $\Delta(s)=E_1(s)-E_0(s)$ the gap, and $\Dmin=\min_s\Delta(s)$ the minimum gap.
The anneal time $T$ needed to stay in the ground state grows as $\Dmin$ shrinks~\cite{albash2018aqc,jansen2007bounds}.
A common rough estimate is $T\propto\Dmin^{-2}$.
We use $\Dmin$ as the figure of merit throughout.

\subsection{Constraint-preserving drivers}
If $[H_D,G]=0$ and $[H_P,G]=0$ for a constraint operator $G$, the evolution conserves $G$.
Starting in the feasible subspace, the state never leaves it.
For a one-hot group the conserved quantity is the number of excited qubits in the group.
The XY term $\tfrac12(X_iX_j+Y_iY_j)$ conserves this number, which is why it serves as the driver here.
Hen and Spedalieri called this approach constrained quantum annealing~\cite{hen2016cqa}.

\section{Model}

\subsection{Problem}
We take $n$ variables, each with $k$ values.
Variable $v$ is encoded in $k$ qubits $x_{vc}\in\{0,1\}$, $c=1,\dots,k$, so $N=nk$.
We label qubits by $q=(v,c)$ and write $\bx=(x_q)$ for a bit string.
The cost is a random quadratic semi-assignment problem,
\begin{equation}
C(\bx)=\sum_q a_q x_q+\sum_{q<q'}W_{qq'}x_qx_{q'},
\end{equation}
with $a_q$ and $W_{qq'}$ drawn from a standard normal distribution.
The first term gives a cost to each value $c$ of each variable $v$.
The second term couples the values chosen for different variables.
In our instances, couplings inside a group are set to zero, since they are constant on feasible states.
The analysis in Section~\ref{sec:bound} allows them.
A state is feasible if every group holds exactly one excitation.
There are $k^n$ feasible states.
Let $\bx^*$ be the feasible optimum and $\bx'$ the second-best feasible state.
We define the feasible cost gap
\begin{equation}
\delta_C=C(\bx')-C(\bx^*)>0 .
\end{equation}
It depends only on the cost, not on any penalty.
It measures how clearly the optimum stands out among the feasible states.
A small $\delta_C$ means that at the end of the anneal the annealer must separate two nearly degenerate answers.

\subsection{Transverse field with penalty}
The penalty is $Q(\bx)=\sum_v(\sum_c x_{vc}-1)^2$.
It vanishes on feasible states and is at least $1$ on every infeasible state.
It enters with a weight $A>0$.
The TF model is
\begin{equation}
H_{\mathrm{TF}}(s)=-(1-s)\sum_q X_q+\frac{s}{\lambda}\big[C+A\,Q\big],
\label{eq:tf}
\end{equation}
on the full $2^N$-dimensional space.
At $s=0$ the transverse field dominates, and the ground state is the equal superposition of all $2^N$ bit strings, infeasible ones included.
As $s$ grows, the penalty pushes the infeasible states up in energy and the cost selects among the feasible ones.
We write $\Dmin^{\mathrm{TF}}$ for its minimum gap, or $\Dmin^{\mathrm{TF}}(A)$ when the dependence on the penalty weight matters.
The factor $\lambda$ is a rescaling constant defined in Section~\ref{sec:rescale}.
The threshold $A^*$ is the infimum of the weights for which the ground state of $C+AQ$ is $\bx^*$. For every $A>A^*$ the ground state is then $\bx^*$, because $Q$ vanishes on feasible states and raises all others.
We compute it exactly by enumeration.
We scan $A/A^*\in\{1.2,1.5,2,3,5\}$.
A weight just above $A^*$ keeps the penalty small but leaves infeasible states close to the optimum.
A large weight separates them clearly but, as shown in Section~\ref{sec:bound}, uses up the hardware range.

\subsection{XY driver}
The XY model has no penalty:
\begin{equation}
H_{\mathrm{XY}}(s)=-(1-s)\sum_v\sum_{c}\tfrac12\big(X_{vc}X_{v,c+1}+Y_{vc}Y_{v,c+1}\big)+\frac{s}{\lambda_0}C .
\label{eq:xy}
\end{equation}
The inner sum runs over a ring inside each group, with $c+1$ taken modulo $k$.
Each driver term moves the single excitation of a group from one qubit to its neighbour on the ring.
Every group therefore keeps exactly one excitation, and the cost needs no penalty.
The factor $\lambda_0$ is defined in Section~\ref{sec:rescale}.
The ground state at $s=0$ is a product over groups of $W$ states~\cite{dur2000three}, the equal superposition of the $k$ one-excitation states of a group.
The dynamics stay in the $k^n$-dimensional feasible subspace, where we diagonalize.
For the XY model, $E_0(s)$, $E_1(s)$ and its minimum gap $\Dmin^{\mathrm{XY}}$ therefore refer to $H_{\mathrm{XY}}(s)$ restricted to this subspace, since states outside it are never reached.

\subsection{Rescaling}\label{sec:rescale}
Substituting $x_i=(1-z_i)/2$, with spins $z_i\in\{-1,1\}$ (the eigenvalues of $Z_i$), turns the problem term into Ising form,
\begin{equation}
\sum_i h_iz_i+\sum_{i<j}J_{ij}z_iz_j+\text{const},
\end{equation}
where $i$ and $j$ run over all qubits $q=(v,c)$.
The $h_i$ are the local fields and the $J_{ij}$ the couplings.
For the TF model they are obtained from $C+AQ$, and for the XY model from $C$ alone.
In the \emph{unscaled} setting, $\lambda=\lambda_0=1$.
In the \emph{hardware} setting, we divide by
\begin{equation}
\lambda=\max\Big(\tfrac14\max_i|h_i|,\ \max_{i<j}|J_{ij}|\Big),
\end{equation}
which maps the coefficients into $|h|\le4$ and $|J|\le1$.
These are the standard ranges of current D-Wave processors, which divide the input Hamiltonian by the largest ratio of a coefficient to its allowed range before programming it~\cite{ohno2026precision,headley2026container}.
An extended coupling range of $[-2,1]$ is also available~\cite{ohno2026precision,headley2026container}.
This changes $\lambda$ by a constant factor and does not affect the dependence on $A$ below.
Both drivers have unit coefficients, so the two settings differ only in the problem term.
In words, $\lambda$ is the factor by which the largest coefficient exceeds the hardware range.
Dividing by $\lambda$ keeps the problem programmable, but it shrinks every energy difference of the problem term by the same factor.
For the TF model the largest coefficient is the penalty coupling, so a larger $A$ means a larger $\lambda$ and a weaker cost.

\section{A bound on the penalty gap}\label{sec:bound}

The minimum gap is never larger than the gap at the end of the anneal.
At $s=1$ the Hamiltonian is diagonal, so its gap can be read off.

\begin{lemma}\label{lem:end}
For $A>A^*$, the gap of~\eqref{eq:tf} at $s=1$ satisfies $\Delta(1)\le\delta_C/\lambda$.
\end{lemma}
\begin{proof}
At $s=1$ the TF Hamiltonian~\eqref{eq:tf} reduces to $H_{\mathrm{TF}}(1)=(C+AQ)/\lambda$.
It is diagonal in the computational basis.
Its eigenstates are therefore the bit strings $\bx$, with energies $E(\bx)=[C(\bx)+AQ(\bx)]/\lambda$.

\emph{Ground state.} For $A>A^*$ the ground state of $C+AQ$ is $\bx^*$, by the definition of $A^*$.
Dividing by $\lambda>0$ does not change the order of the energies, so $\bx^*$ is also the ground state of $H_{\mathrm{TF}}(1)$.
Since $\bx^*$ is feasible, $Q(\bx^*)=0$ and $E_0(1)=C(\bx^*)/\lambda$.

\emph{First excited state.} $E_1(1)$ is the lowest energy among all bit strings other than $\bx^*$,
\begin{equation*}
E_1(1)=\min_{\bx\neq\bx^*}\frac{C(\bx)+AQ(\bx)}{\lambda}.
\end{equation*}
A minimum over a set is never larger than the value at any member of the set.
The second-best feasible state $\bx'$ is one such member, and $Q(\bx')=0$.
Hence $E_1(1)\le C(\bx')/\lambda$.

\emph{Gap.} Subtracting the two results gives $\Delta(1)=E_1(1)-E_0(1)\le[C(\bx')-C(\bx^*)]/\lambda=\delta_C/\lambda$.
\end{proof}

Lemma~\ref{lem:end} says that the gap at the end of the anneal is at most the rescaled cost difference between the two best feasible answers.
If the first excited state at $s=1$ is infeasible, the gap is smaller still.

\begin{lemma}\label{lem:scale}
Let $w=\max|W_{qq'}|$ over pairs $q,q'$ inside the same group. In the hardware setting, $\lambda\ge A/2-w/4$.
\end{lemma}
\begin{proof}
Consider one group $v$. For binary variables $x^2=x$, so expanding the square gives
\begin{equation*}
\Big(\sum_c x_{vc}-1\Big)^2=2\sum_{c<c'}x_{vc}x_{vc'}-\sum_c x_{vc}+1 .
\end{equation*}
The penalty $AQ$ therefore contains the term $2A\,x_{vc}x_{vc'}$ for every pair $c<c'$ in the group.

Substituting $x=(1-z)/2$ into a product of two bits gives
\begin{equation*}
x_{vc}x_{vc'}=\tfrac14\big(1-z_{vc}-z_{vc'}+z_{vc}z_{vc'}\big).
\end{equation*}
The penalty term thus contributes $2A/4=A/2$ to the coupling $J_{(vc),(vc')}$.
The cost term $W_{(vc),(vc')}x_{vc}x_{vc'}$ contributes $W_{(vc),(vc')}/4$ in the same way.
No other term of $C+AQ$ contains $z_{vc}z_{vc'}$, so
\begin{equation*}
J_{(vc),(vc')}=\frac A2+\frac{W_{(vc),(vc')}}4 .
\end{equation*}
By the triangle inequality, $|J_{(vc),(vc')}|\ge A/2-|W_{(vc),(vc')}|/4\ge A/2-w/4$.
Finally, $\lambda$ is at least the largest $|J_{ij}|$ by its definition, and hence at least $|J_{(vc),(vc')}|$.
\end{proof}

Lemma~\ref{lem:scale} thus shows why the penalty, and not the cost, sets the coefficient range once $A$ is large.

\begin{proposition}\label{prop:main}
For $A>\max(A^*,w/2)$, the TF model with hardware rescaling satisfies
\begin{equation}
\Dmin^{\mathrm{TF}}(A)\le\frac{\delta_C}{\lambda(A)}\le\frac{4\,\delta_C}{2A-w}.
\label{eq:bound}
\end{equation}
The XY gap $\Dmin^{\mathrm{XY}}$ does not depend on $A$. Hence the gap ratio grows at least linearly,
\begin{equation}
r(A)=\frac{\Dmin^{\mathrm{XY}}}{\Dmin^{\mathrm{TF}}(A)}\ge\frac{\Dmin^{\mathrm{XY}}}{4\,\delta_C}\,(2A-w).
\label{eq:ratio}
\end{equation}
\end{proposition}
\begin{proof}
The minimum gap is the smallest gap along the anneal, so $\Dmin^{\mathrm{TF}}(A)\le\Delta(1)$.
Lemma~\ref{lem:end} bounds $\Delta(1)$ by $\delta_C/\lambda(A)$, which gives the first inequality in~\eqref{eq:bound}.
For $A>w/2$, Lemma~\ref{lem:scale} gives $\lambda(A)\ge(2A-w)/4>0$.
Taking reciprocals reverses the inequality, $1/\lambda(A)\le4/(2A-w)$, and multiplying by $\delta_C$ gives the second inequality.
The XY Hamiltonian~\eqref{eq:xy} does not contain $A$, so $\Dmin^{\mathrm{XY}}$ does not depend on $A$.
Dividing $\Dmin^{\mathrm{XY}}$ by both sides of~\eqref{eq:bound} gives~\eqref{eq:ratio}.
\end{proof}

The proposition combines the two lemmas.
Under rescaling, the cost difference that sets the final gap is divided by a factor that grows linearly with $A$.
The upper bound on the TF gap therefore falls as $1/A$.
The XY model has no penalty, so its gap does not change, and the ratio of the two gaps must grow at least linearly in $A$.

\begin{corollary}\label{cor:raw}
Without rescaling ($\lambda=1$), $\Dmin^{\mathrm{TF}}\le\delta_C$ for all $A>A^*$. The bound does not depend on $A$.
\end{corollary}
\begin{proof}
With $\lambda=1$, Lemma~\ref{lem:end} gives $\Delta(1)\le\delta_C$ for every $A>A^*$, and $\Dmin^{\mathrm{TF}}\le\Delta(1)$.
\end{proof}

Without rescaling the penalty raises the infeasible states but leaves the feasible energies untouched, so the bound stays at $\delta_C$ for every $A$.
Any gap difference that remains must then come from the spectra of the two drivers.

In our instances $w=0$, so~\eqref{eq:bound} reads $\Dmin^{\mathrm{TF}}\le2\delta_C/A$.
We also find $\lambda=A/2$ exactly in every instance: the penalty coupling is always the largest coefficient.

\begin{remark}
A small gap at the end of the anneal matters physically for two reasons.
First, the schedule must slow down near $s=1$.
Second, the energy splitting between $\bx^*$ and $\bx'$ on the device shrinks as $1/A$.
Thermal noise and control errors can then no longer separate the best and second-best solutions.
\end{remark}

\begin{remark}
The bound has three limits.
It is an upper bound on the TF gap, and the true minimum can occur earlier in the anneal.
It gives no lower bound on the XY gap, which still needs numerics.
It says nothing about how either gap scales with $N$.
\end{remark}

\section{Numerical method}

We compute $\Delta(s)$ by exact diagonalization.
Small matrices use dense diagonalization and larger ones use the Lanczos routine \texttt{eigsh} in SciPy~\cite{virtanen2020scipy}.
For each instance we evaluate 41 points in $s$ and refine the minimum with a bounded scalar search.
The TF model is solved on the full space up to $N=18$.
The XY model lives in the $k^n$ subspace, so we reach $N=30$.
We use $k\in\{3,4\}$ and 20 random instances per size.
For every instance we check that the feasible optimum of the QUBO equals the optimum in the XY subspace.
As a TF baseline we take the best $A$ per instance, which is generous to the penalty method.

\section{Results}

\begin{figure}[htbp]
\centering
\includegraphics[width=0.62\linewidth]{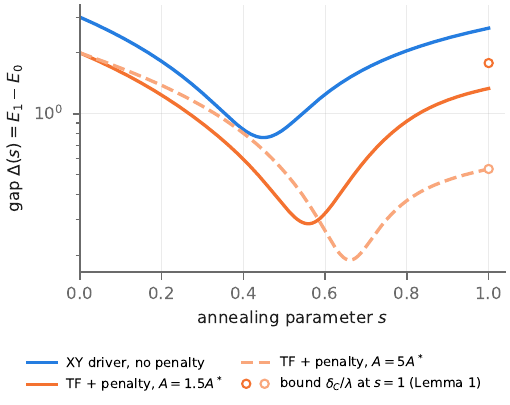}
\caption{Gap along the anneal for one instance ($n=4$, $k=3$, $N=12$) with hardware rescaling.
Open circles mark the bound $\delta_C/\lambda$ of Lemma~\ref{lem:end} at $s=1$, in the colour of the corresponding curve.
For $A=5A^*$ the gap ends on the bound.
For $A=1.5A^*$ it ends below the bound, because the first excited state at $s=1$ is then infeasible.
Raising $A$ from $1.5A^*$ to $5A^*$ lowers the whole TF curve in the second half of the anneal.}
\label{fig:s}
\end{figure}

\begin{figure}[htbp]
\centering
\includegraphics[width=\linewidth]{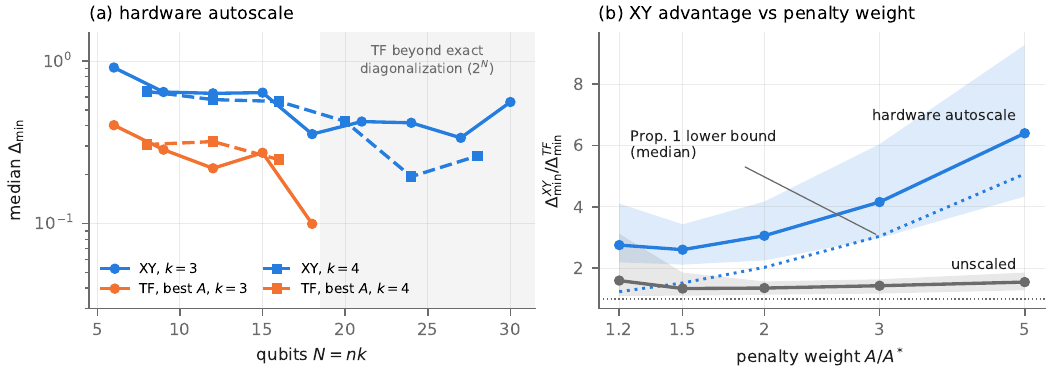}
\caption{(a) Median minimum gap versus qubit number with hardware rescaling. TF uses the best $A$ per instance. The TF model needs the full $2^N$ space, so exact diagonalization stops at $N=18$ ($k=3$) and $N=16$ ($k=4$). The shaded region is reached only by the XY model, which lives in the $k^n$ feasible subspace.
(b) Per-instance ratio $\Dmin^{\mathrm{XY}}/\Dmin^{\mathrm{TF}}$ versus penalty weight, pooled over sizes. Lines are medians and bands are interquartile ranges. The dotted line is the median of the lower bound~\eqref{eq:ratio}.}
\label{fig:main}
\end{figure}

\subsection{A single instance}
Fig.~\ref{fig:s} shows $\Delta(s)$ for one instance with $n=4$ and $k=3$.
The XY gap is larger at every $s$.
Its minimum, $0.76$, lies near the middle of the anneal at $s=0.45$.
For TF, a larger $A$ moves the minimum later and makes it deeper: it is $0.29$ at $s=0.56$ for $A=1.5A^*$ and $0.19$ at $s=0.66$ for $A=5A^*$.
The two TF curves start from the same value, because the driver is not rescaled.
They separate in the second half of the anneal, where the problem term takes over.
Raising $A$ from $1.5A^*$ to $5A^*$ raises $\lambda$ from $0.88$ to $2.93$, so the cost seen by the annealer becomes about three times weaker.
The gap ratio against XY grows accordingly, from $2.7$ to $4.0$.
At $s=1$ the gap reaches the bound of Lemma~\ref{lem:end} for $A=5A^*$ and lies below it for $A=1.5A^*$, where an infeasible state is the first excited state.

\subsection{Rescaling accounts for most of the gap loss}
Table~\ref{tab:ratio} and Fig.~\ref{fig:main}(b) give the gap ratio.
With hardware rescaling, the median ratio against the best-tuned penalty is $2.28$.
The interquartile range is $1.78$--$2.84$ over 160 instances.
Without rescaling the median is only $1.25$.
So most of the advantage of the XY driver comes from rescaling.
On a logarithmic scale, the rescaling accounts for about three quarters of the advantage.
In $5\%$ of instances the XY gap is smaller than the best TF gap.

\begin{table}[htbp]
\centering
\caption{Median of the per-instance ratio $\Dmin^{\mathrm{XY}}/\Dmin^{\mathrm{TF}}$ by penalty weight (all sizes pooled).}
\label{tab:ratio}
\begin{tabular}{lcccccc}
\toprule
$A/A^*$ & 1.2 & 1.5 & 2 & 3 & 5 & best $A$\\
\midrule
hardware rescaling & 2.76 & 2.61 & 3.06 & 4.16 & 6.40 & 2.28\\
unscaled           & 1.60 & 1.34 & 1.36 & 1.43 & 1.55 & 1.25\\
\bottomrule
\end{tabular}
\end{table}

\subsection{The ratio follows the bound}
With rescaling, the median ratio rises from $2.61$ at $A=1.5A^*$ to $6.40$ at $5A^*$ (Table~\ref{tab:ratio}).
This growth is consistent with the linear lower bound~\eqref{eq:ratio}.
The median of the lower bound tracks the data and stays below it (Fig.~\ref{fig:main}(b)).
Without rescaling the ratio is roughly flat. This is consistent with Corollary~\ref{cor:raw}, whose bound does not force any dependence on $A$, although a constant bound alone does not imply a flat ratio.
The best TF weight sits close to threshold: $A\le1.5A^*$ in most instances.

The bound holds in all 1600 TF runs.
Table~\ref{tab:tight} shows how close it is.
A ratio close to $1$ means that the gap at the end of the anneal limits the whole anneal.
A ratio well below $1$ means that a narrower bottleneck occurs earlier in the anneal.
With rescaling, the measured gap reaches $43\%$ of the bound at $A=1.2A^*$ and $81\%$ at $5A^*$.
The bound is therefore tighter at large $A$, where the penalty costs most.
Because $\lambda=A/2$ in our instances, the ratio in Table~\ref{tab:tight} equals $\Dmin^{\mathrm{TF}}A/(2\delta_C)$, and its levelling off for $A\ge2A^*$ shows that the TF gap there decays nearly as $1/A$.
Near threshold the bound is loose, because the minimum gap is then set by infeasible states close in energy to $\bx^*$ in the middle of the anneal.
The median ratio of $2.28$ at the best weight is therefore a numerical finding, not a prediction of Proposition~\ref{prop:main}.

\begin{table}[htbp]
\centering
\caption{Median of $\Dmin^{\mathrm{TF}}/(\delta_C/\lambda)$. A value of 1 means the bound is attained.}
\label{tab:tight}
\begin{tabular}{lccccc}
\toprule
$A/A^*$ & 1.2 & 1.5 & 2 & 3 & 5\\
\midrule
hardware rescaling & 0.43 & 0.61 & 0.69 & 0.75 & 0.81\\
unscaled           & 0.42 & 0.54 & 0.52 & 0.51 & 0.46\\
\bottomrule
\end{tabular}
\end{table}

\subsection{Size dependence}
Fig.~\ref{fig:main}(a) shows the median gap against $N$.
The TF model must be diagonalized on all $2^N$ bit strings and stops at $N=18$, while the XY model needs only the $k^n$ feasible states and reaches $N=30$.
The XY curve lies above the TF curve at every size we can compare, and both decay slowly. The XY median is still $0.26$--$0.56$ at $N=27$--$30$.
An exponential fit over the common sizes gives the TF gap a decay about $1.5$ times faster per qubit than the XY gap, although with $20$ instances per size these rates are rough.

The per-instance ratio grows slowly with $N$, from a median of $2.2$ at $N=6$ to $3.0$ at $N=18$ for $k=3$, and from $1.7$ to $2.4$ between $N=8$ and $N=16$ for $k=4$. At $N=18$ the XY gap is larger in every instance.
This growth follows the rescaling.
The threshold $A^*$ rises with size, so the TF factor $\lambda$ grows faster than the XY factor $\lambda_0$.
At each size the median of $\lambda/\lambda_0$, $1.5$--$2.9$ for $k=3$ and $1.7$--$2.4$ for $k=4$, stays close to the median gap ratio.
Our size range is too short to tell a change in the decay rate from a finite-size trend, so we read the advantage as a constant factor that may grow mildly with size.

\subsection{Finite-time success probability}
A larger gap does not by itself guarantee a higher success probability at finite time.
We therefore run closed-system anneals with the linear schedule of~\eqref{eq:tf} and~\eqref{eq:xy}, $s=t/T$, where $t$ is time and $T$ the total anneal time.
Time is measured in units of the inverse driver coefficient, with $\hbar=1$.
We use second-order Trotter steps of length $dt\le0.05$.
The success probability $\psucc$ is the probability of ending in $\bx^*$.
Against exact propagation, the Trotter error in $\psucc$ is below $4\times10^{-4}$.
As TF baseline we take, for each instance and each $T$, the best of the five penalty weights.
This oracle choice is again generous to the penalty method.
We summarise each instance by $T_{0.9}$, the anneal time at which $\psucc$ first reaches $0.9$, interpolated on a log grid over $T\in[1,200]$.
The speed-up of an instance is $T_{0.9}^{\mathrm{TF}}/T_{0.9}^{\mathrm{XY}}$. We run 20 instances per size up to $N=16$. At $N=18$ one instance needs about $8\times10^4$ Trotter steps on a $2^{18}$-dimensional state per penalty setting, so we stop at $N=16$.

\begin{figure}[htbp]
\centering
\includegraphics[width=\linewidth]{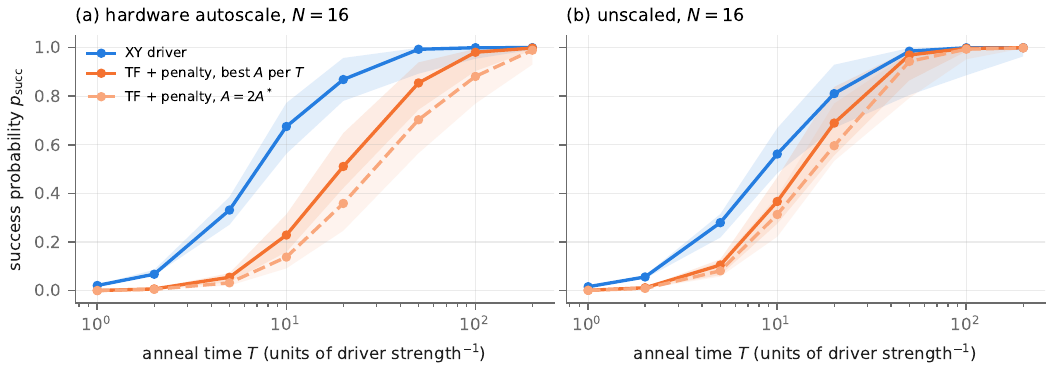}
\caption{Success probability versus anneal time for $N=16$ ($n=4$, $k=4$). Lines are medians over instances and bands are interquartile ranges.
The TF ``best $A$'' curve picks the best of five penalty weights separately at every $T$.}
\label{fig:anneal}
\end{figure}

Fig.~\ref{fig:anneal} shows the result for $N=16$.
With hardware rescaling the XY driver reaches high success several times sooner than TF.
Without rescaling the curves are much closer.
Table~\ref{tab:t90} gives $T_{0.9}$ by size.
With rescaling the median speed-up over the best-tuned penalty is $2.9$ (interquartile range $1.7$--$4.7$).
At the fixed weight $A=2A^*$ it is $3.3$--$5.7$ and grows with $N$ over this range.
Without rescaling the median speed-up is $1.3$, and TF is faster in $31\%$ of instances.
As for the gap, most of the advantage comes from rescaling.

\begin{table}[htbp]
\centering
\caption{Median $T_{0.9}$ and median per-instance speed-up $T_{0.9}^{\mathrm{TF}}/T_{0.9}^{\mathrm{XY}}$. TF uses the best penalty weight at each $T$.}
\label{tab:t90}
\begin{tabular}{lcccccc}
\toprule
& \multicolumn{3}{c}{hardware rescaling} & \multicolumn{3}{c}{unscaled}\\
\cmidrule(lr){2-4}\cmidrule(lr){5-7}
$N$ & XY & TF & speed-up & XY & TF & speed-up\\
\midrule
6  & 7.9  & 24.6 & 3.1 & 19.1 & 30.5 & 1.4\\
8  & 12.2 & 40.1 & 2.4 & 32.1 & 31.4 & 1.1\\
9  & 14.4 & 40.7 & 2.8 & 26.7 & 24.9 & 1.3\\
12 & 18.8 & 53.7 & 2.9 & 29.6 & 42.3 & 1.4\\
15 & 21.2 & 55.2 & 3.5 & 27.6 & 49.1 & 2.0\\
16 & 25.1 & 63.6 & 2.3 & 33.5 & 40.3 & 1.2\\
\bottomrule
\end{tabular}
\end{table}

The speed-up follows the gap ratio closely.
Across instances, the gap ratio and the $T_{0.9}$ speed-up have Spearman correlation $0.89$ with rescaling and $0.84$ without.
Let $r$ be the gap ratio $\Dmin^{\mathrm{XY}}/\Dmin^{\mathrm{TF}}$ at the best $A$.
The speed-up is smaller than $r^2$, with median $0.63\,r^2$ under rescaling.
If the anneal time scaled exactly as $\Dmin^{-2}$, the speed-up would equal $r^2$.
The smaller value shows that other parts of the spectrum, not only the minimum gap, also set the anneal time.
The best weight for success also stays near threshold: $A\le1.5A^*$ is best in most instances at every $T$.
At short times a second effect adds to the gap.
The XY anneal starts inside the $k^n$ feasible subspace, while TF starts spread over all $2^N$ states.
This search-space effect explains part of the XY advantage at $T\lesssim5$.
At long times the gap dominates.

\section{Discussion}\label{sec:discussion}

\subsection{Possible hardware implications}
The penalty uses the largest couplings on the chip to enforce feasibility, so after rescaling the cost that actually selects the answer gets only a small share of the available range.
Proposition~\ref{prop:main} quantifies this trade-off at the end of the anneal, and a native constraint-preserving driver would remove it.
On flux-qubit annealers such a driver needs nonstoquastic coupling, which has so far been shown only on two qubits~\cite{ozfidan2020nonstoquastic}.
Transmons with capacitive or tunable couplers already have excitation exchange~\cite{krantz2019guide,yan2018tunable}, and a ring of exchange couplings inside each group of three or four qubits fits nearest-neighbour layouts.
The cost would still need longitudinal fields and ZZ couplings between groups.
Whether a single tunable coupler can be swept from mainly XY to mainly ZZ during a schedule is an open hardware question.
These remarks are qualitative, since our model contains no device physics beyond the coefficient range.

\subsection{Limitations}
Our random instances are easy: their gaps decay slowly with $N$, so they cannot test a scaling advantage, and instances with small avoided crossings are needed for that.
The head-to-head comparison also stops at $N=18$, because the TF model needs the full $2^N$ space.
In principle, Lemma~\ref{lem:end} bounds the TF gap at any $N$ using only the feasible states, but near the best penalty weight it is too loose: on our instances it certifies an XY advantage of only about one, against a measured factor above two.
Our rescaling model follows D-Wave, whereas a transmon device has different limits, such as the ratio of exchange strength to residual ZZ coupling.
Finally, our dynamics are closed and noiseless.
We do not model decoherence, thermal excitation or leakage, which decide the success probability on a real device.

\subsection{Relation to prior work}
Our results fit with the earlier studies cited in the introduction.
The median advantage of $2.28$ is close to the factor of about three that Hen and Spedalieri found for graph partitioning~\cite{hen2016cqa}.
In that study the penalty Hamiltonian was divided by $n$ to keep the energy extensive.
This is itself a rescaling, so part of their factor may have the same origin as ours.
Our unrescaled results agree with those of Igata et al.~\cite{igata2024cqa}: without rescaling the median gap ratio is only $1.25$, and TF is faster in $31\%$ of instances.
The clear advantage appears only once the rescaling is included.
Lemma~\ref{lem:end} uses the same endpoint argument as Gupta and Hassan~\cite{gupta2026gap}, but for a different purpose: it shows how the penalty weight and the rescaling lower this cap for the TF model.
Proposition~\ref{prop:main} turns the qualitative argument of Doucet et al.~\cite{doucet2026thermo} into a bound on the gap.
Ide and Tanaka relate penalty and constrained annealing through effective second-order couplings that appear at large $A$~\cite{ide2026sampling}. Our bound concerns the gap instead and holds for any $A>A^*$.

\section{Conclusion}
A one-hot penalty costs minimum gap mainly through dynamic range.
Under hardware rescaling the TF gap is bounded by $4\delta_C/(2A-w)$, while without rescaling the bound loses its dependence on $A$, and the exact-diagonalization results agree with both regimes.
An XY driver gives a median gap $2.28$ times larger than a penalty with tuned weight, and the advantage is larger still when the weight is chosen conservatively.
Finite-time anneals show the same picture in success probability, with a median $2.9$-fold shorter anneal time under rescaling and a $1.3$-fold shorter one without.
The slow growth of the advantage with problem size follows the same mechanism, since the penalty threshold, and with it the TF rescaling factor, rises with size.
Next steps are harder instance families, a rescaling model based on transmon couplers, and open-system simulations.

\backmatter

\bmhead{Acknowledgements}
We acknowledge the computational resources provided by the Aalto Science-IT project.

\section*{Statements and Declarations}

\bmhead{Funding}
No specific funding was received for this work.

\bmhead{Competing interests}
The author has no competing interests to declare that are relevant to the content of this article.

\bmhead{Data availability}
The instances, gap data and anneal results that support the findings of this study are available from the author on reasonable request.

\bmhead{Code availability}
The exact-diagonalization and annealing code is available from the author on reasonable request.

\bmhead{Author contributions}
Z.Y. conceived the study, performed the analysis and simulations, and wrote the manuscript.

\bmhead{Use of AI tools}
The AI assistant Claude (Anthropic) was used to help analyse the numerical results and to draft parts of the text.
The author checked all results and text and takes full responsibility for the content of this article.

\bmhead{Ethics approval and consent to participate}
Not applicable.

\bmhead{Consent for publication}
Not applicable.

\end{document}